\documentclass[nofootinbib,aps,11pt]{revtex4-1}
\usepackage{fontspec}
\usepackage{amsmath,amssymb,amsfonts,bm,mathtools}
\usepackage{booktabs,array,graphicx}
\usepackage{placeins}
\usepackage{hyperref}
\usepackage{pgfplots}
\pgfplotsset{compat=1.17}
\hypersetup{colorlinks=true,linkcolor=blue,citecolor=blue,urlcolor=blue}

\newcommand{\dd}{\mathrm{d}}

\begin{document}
\title{Exothermic Scalar Dark Matter from $A_4\times U(1)_D$ Symmetry Breaking}
\author{An Liu}
\email{liuan7@mail2.sysu.edu.cn}
\author{Hong-Hao Zhang}
\email[Corresponding author. ]{zhh98@mail.sysu.edu.cn}
\affiliation{School of Physics, Sun Yat-Sen University, Guangzhou 510275, China}
\date{December 24, 2026}
\begin{abstract}
Motivated by the $248\,\mathrm{keV}$ nuclear recoil candidate reported by LUX-ZEPLIN, we study exothermic scalar dark matter in an extension of the Standard Model with $A_4\times U(1)_D$ symmetry. The vacuum alignment of a single complex scalar triplet generates the dark photon mass and preserves two independent $Z_2$ parities that stabilize two distinct dark matter components. The $A_4$ scalar sector generates a symmetry-protected mass splitting that sets the characteristic recoil energy, while the weakly gauged $U(1)_D$ sector controls the nuclear scattering strength through dark photon kinetic mixing. Higgs portal couplings of order $10^{-3}$ or smaller suppress elastic scattering while retaining appreciable exothermic signals. The thermal relic abundance is mainly determined by $\chi\chi\to VV$ and $\chi\chi\to h_2h_2$ in the region of interest, while annihilation into Standard Model particles is strongly suppressed. We combine the relic abundance requirement with ATLAS Higgs measurements, LZ recoil constraints, BaBar dark photon searches and approximate INTEGRAL/SPI limits on the photon signal from $s_j\to a_j+3\gamma$. With the NEST detector response, the expected event count in the $225$--$271~\mathrm{keV}$ window reaches approximately 1.1 for dark matter masses of order $100~\mathrm{GeV}$.
\end{abstract}
\maketitle

\section{Introduction}\label{sec:intro}
Despite compelling cosmological evidence for dark matter~\cite{Planck2018}, its particle nature remains unknown. Direct detection experiments have placed increasingly stringent constraints on elastic scattering between dark matter and nuclei~\cite{Schumann2019,LZ2025,XENON2025,PandaX2025}, for which the recoil spectrum typically decreases rapidly with increasing recoil energy under conventional interaction assumptions. The LUX-ZEPLIN Collaboration recently reported a nuclear recoil candidate with a reconstructed energy of $248\pm23_{\rm stat}\pm23_{\rm sys}~\mathrm{keV}$ in an exposure of $2.84\,\mathrm{tonne\,yr}$~\cite{LZ2026}. Among the interaction hypotheses examined by LZ, the maximum local significance reaches $3.4\sigma$, corresponding to a global significance of $2.6\sigma$ after accounting for the look-elsewhere effect. Such a high recoil energy motivates consideration of inelastic dark matter scattering.

Several possible interpretations of the LZ candidate have been proposed, including fermionic dark matter absorption, boosted dark matter, elastic scattering and inelastic scattering~\cite{LouAbsorption2026,LiangBoosted2026,DiMauro2026,Choudhury2026,Anwar2026OneEvent,Unwin2026AxionPortal}. Inelastic dark matter introduces an additional energy scale into the nuclear recoil spectrum through the mass splitting between nearly degenerate states~\cite{Tucker2001,Graham2010}, and its distinctive kinematics have been extensively investigated in direct detection searches over extended recoil energy ranges~\cite{Bramante2016,XENON100High2017,LUXEFT2021,PICOInelastic2023,XENON1THigh2024}. Endothermic scattering, in which the incident dark matter particle undergoes a transition to a heavier state, has been widely studied as a possible explanation of the LZ event~\cite{DiMauro2026,WangXiao2026,Das2026,Du2026,Bisal2026,Zhu2026,Langhoff2026,KumarPrajapati2026,JhoEndothermic2026,Choudhury2026,PradhanSarkar2026,Radion2026,LeeYoun2026MixingSuppressed,LeeYoun2026AnomalyMediation,OkadaLZ2026,Su2026,LianYang2026Sneutrino,LianYang2026SinglinoHiggsino,Unwin2026HeavyHiggsino,BandyopadhyayBorahBorah2026,BorahMahapatraNathPaul2026}. However, the kinetic energy required to overcome the mass splitting makes this interpretation particularly sensitive to the high velocity tail of the Galactic halo. Exothermic scattering provides an alternative possibility by releasing energy through a transition to a lighter state, allowing large nuclear recoils even at low incident velocities. Exothermic interpretations of the LZ event have been explored in Refs.~\cite{Dent2026,deLima2026,Baer2026,Jho2026,Sheikh2026,Kim2026,Fan2026,AnAxionLZ2026,HeHadrophilic2026,XingLZ2026,RoyZupan2026,GhorbaniLZ2026}. For example, thermal quasi-pNGB dark matter can produce exothermic nuclear recoils through transitions between a stable scalar and its long-lived partner, while the small mass splitting suppresses Higgs-mediated elastic scattering~\cite{Sheikh2026}.

For exothermic scalar dark matter, the mass splitting and the interaction responsible for the transition can originate from the potential and kinetic terms of the same complex scalar multiplet~\cite{Tucker2001,DarkPhotonIDM2021}. The stability of the lighter states can be ensured by residual subgroups of spontaneously broken discrete flavor symmetries~\cite{Hirsch2010,Discrete2023,LandiniMarcianoMescia2026}. In particular, the vacuum alignment of an $A_4$ scalar triplet along one component can preserve a residual $Z_2$ symmetry under which the remaining two components are odd~\cite{Boucenna2011,Ishimori2010}. We therefore extend the Standard Model with an $A_4\times U(1)_D$ symmetry and introduce a single complex scalar triplet of $A_4$ carrying unit dark gauge charge. The aligned vacuum generates the dark photon mass and preserves two independent $Z_2$ parities, stabilizing two dark flavors, each with a nearly degenerate excited partner. Transitions between the real and imaginary components of each dark flavor, which form the ground and excited states, are mediated by the dark gauge interaction through its off-diagonal scalar current~\cite{LDMX2019,DarkPhotonIDM2021,TangGu2026}.

In our model, the scalar potential determines the energy released in an exothermic transition, whereas the dark gauge interaction controls its scattering rate through kinetic mixing with hypercharge~\cite{Holdom1986,DarkPhotonReview2021}. The Higgs portal contributes only to elastic scattering, allowing the elastic recoil rate to be independently suppressed while retaining an appreciable exothermic signal. An appreciable exothermic recoil rate also requires a substantial population of excited states to survive until the present epoch. We therefore investigate the thermal evolution of the dark scalars and the nuclear recoil yield near the LZ candidate energy in the parameter region consistent with the observed dark matter relic abundance~\cite{LZ2026,Planck2018}. The radiative transition between the excited and ground states, $s_j\to a_j+3\gamma$, induced by the same vector portal provides a complementary test of the recoil interpretation~\cite{Krnjaic2025,McDermott2018}. We constrain the parameter space using the relic abundance, Higgs measurements, nuclear recoil searches, dark photon searches and diffuse photon observations~\cite{LZ2025,BaBar2014,LHCb2020}.

The remainder of this paper is organized as follows. In Sec.~\ref{sec:model}, we introduce the model and discuss its scalar mass spectrum and residual symmetries. In Sec.~\ref{sec:recoil}, we study exothermic nuclear scattering and the resulting recoil spectra. The thermal evolution of dark matter and its relic abundance are discussed in Sec.~\ref{sec:thermal}. In Sec.~\ref{sec:constraints}, we explore the viable parameter space under various experimental constraints. Finally, we present our conclusions in Sec.~\ref{sec:conclusions}.

\section{Model and Symmetry Breaking}\label{sec:model}

We consider exothermic scalar dark matter in an extension of the Standard Model with $A_4\times U(1)_D$ symmetry. The dark sector consists of a complex $A_4$ scalar triplet $\Phi=(\Phi_1,\Phi_2,\Phi_3)^T$ with unit $U(1)_D$ charge and the corresponding dark gauge boson $V_\mu$, referred to as the dark photon throughout this work. All SM fields transform trivially under $A_4$ and carry no $U(1)_D$ charge. The field content and symmetry assignments are summarized in Table~\ref{tab:fields}.

\begin{table}[!ht]
\begin{ruledtabular}
\begin{tabular}{ccccc}
Field & $SU(2)_L$ & $U(1)_Y$ & $A_4$ & $U(1)_D$ \\
\hline
$\Phi$    & $\mathbf{1}$ & $0$            & $\mathbf{3}$ & $+1$ \\
$V_\mu$   & $\mathbf{1}$ & $0$            & $\mathbf{1}$ & $0$ \\
$H$       & $\mathbf{2}$ & $+\frac{1}{2}$ & $\mathbf{1}$ & $0$ \\
SM        & \textemdash  & \textemdash    & $\mathbf{1}$ & $0$
\end{tabular}
\end{ruledtabular}
\caption{Field content and symmetry assignments under $SU(2)_L\times U(1)_Y\times A_4\times U(1)_D$. The SM fields retain their usual electroweak representations.}
\label{tab:fields}
\end{table}

The group $A_4$ has four irreducible representations $\mathbf{1}$, $\mathbf{1}'$, $\mathbf{1}''$ and $\mathbf{3}$~\cite{Ishimori2010}, and we use a basis in which the triplet representation matrices are real. In this basis, the generators $S$ and $T$ satisfy $S^2=T^3=(ST)^3=\mathbb{I}$ and are given by
\begin{equation}
S=\operatorname{diag}(1,-1,-1),
\qquad
T=
\begin{pmatrix}
0&1&0\\
0&0&1\\
1&0&0
\end{pmatrix}.
\label{eq:a4-generators}
\end{equation}
The tensor product of two triplets decomposes as $\mathbf{3}\otimes\mathbf{3}=\mathbf{1}\oplus\mathbf{1}'\oplus\mathbf{1}''\oplus\mathbf{3}_s\oplus\mathbf{3}_a$. The singlet contractions of two triplets $a$ and $b$ in this basis are given by
\begin{align}
(ab)_{\mathbf{1}}
&=a_1b_1+a_2b_2+a_3b_3,
\nonumber\\
(ab)_{\mathbf{1}'}
&=a_1b_1+\omega a_2b_2+\omega^2a_3b_3,
\nonumber\\
(ab)_{\mathbf{1}''}
&=a_1b_1+\omega^2a_2b_2+\omega a_3b_3,
\label{eq:a4-singlet-contractions}
\end{align}
where $\omega=e^{2\pi i/3}$. In our convention, $T$ acts as $\omega^2$ and $\omega$ on the representations $\mathbf{1}'$ and $\mathbf{1}''$, respectively. These contractions are used to construct the scalar potential invariant under both $A_4$ and $U(1)_D$.

The two Abelian gauge fields can mix through a renormalizable kinetic term~\cite{Holdom1986}. The Lagrangian of the model is given by
\begin{equation}
\mathcal{L}
=
\mathcal{L}_{\rm SM}^{(0)}
-\frac{1}{4}V_{\mu\nu}V^{\mu\nu}
-\frac{\epsilon_Y}{2}B_{\mu\nu}V^{\mu\nu}
+(D_\mu\Phi)^\dagger D^\mu\Phi
-V(H,\Phi),
\label{eq:lagrangian}
\end{equation}
where $\mathcal{L}_{\rm SM}^{(0)}$ denotes the SM Lagrangian excluding the Higgs potential.
Here $D_\mu\Phi=(\partial_\mu+ig_DV_\mu)\Phi$ and $V_{\mu\nu}=\partial_\mu V_\nu-\partial_\nu V_\mu$, with dark gauge coupling $g_D$. The hypercharge kinetic mixing $\epsilon_Y$ gives $\epsilon\simeq\epsilon_Y\cos\theta_W$ at low energies, where the coupling to the electromagnetic current is $e\epsilon$~\cite{Curtin2015,Fabbrichesi2021}. As detailed below, the vacuum alignment $\langle\Phi\rangle$ spontaneously breaks $U(1)_D$, giving the dark photon a mass $m_V=g_Dv_\Phi$ at leading order in kinetic mixing.

For the field content in Table~\ref{tab:fields}, the most general renormalizable scalar potential invariant under the gauge and $A_4$ symmetries is
\begin{align}
V(H,\Phi)={}&-\mu_H^2 H^\dagger H+\lambda_H(H^\dagger H)^2
-\mu_\Phi^2(\Phi^\dagger\Phi)_{\mathbf 1}\nonumber\\
&+\lambda\big[(\Phi^\dagger\Phi)_{\mathbf 1}\big]^2
+\lambda_A(\Phi^\dagger\Phi)_{\mathbf 1'}(\Phi^\dagger\Phi)_{\mathbf 1''}\nonumber\\
&+\kappa(\Phi\Phi)_{\mathbf 1}(\Phi^\dagger\Phi^\dagger)_{\mathbf 1}
-\frac{i\eta}{2}\big[(\Phi^\dagger\Phi)_{\mathbf 3_s}
                     (\Phi^\dagger\Phi)_{\mathbf 3_a}\big]_{\mathbf 1}\nonumber\\
&+\lambda_{H\Phi}(H^\dagger H)(\Phi^\dagger\Phi)_{\mathbf 1}.
\label{eq:Vgeneral}
\end{align}

With $I_1=(\Phi^\dagger\Phi)_{\mathbf{1}}$, the quartic singlet products from Eq.~\eqref{eq:a4-singlet-contractions} are
\begin{align}
I_A&=(\Phi^\dagger\Phi)_{\mathbf1'}(\Phi^\dagger\Phi)_{\mathbf1''}
=\sum_i|\Phi_i|^4-\sum_{i<j}|\Phi_i|^2|\Phi_j|^2,\nonumber\\
I_\Delta&=(\Phi\Phi)_{\mathbf1}(\Phi^\dagger\Phi^\dagger)_{\mathbf1}
=\left|\sum_i\Phi_i^2\right|^2.
\label{eq:a4-singlet-products}
\end{align}

The components of $(ab)_{\mathbf{3}_s}$ and $(ab)_{\mathbf{3}_a}$ are given by $a_jb_k+a_kb_j$ and $a_jb_k-a_kb_j$, respectively, with cyclic permutations of the indices. To establish an independent basis for the quartic scalar potential, we note that the invariants formed from two symmetric or two antisymmetric triplet contractions can be reduced to the singlet invariants as
\begin{align}
\big[(\Phi^\dagger\Phi)_{\mathbf3_s}
     (\Phi^\dagger\Phi)_{\mathbf3_s}\big]_{\mathbf1}
&=\frac13 I_1^2-\frac43 I_A+I_\Delta,\nonumber\\
\big[(\Phi^\dagger\Phi)_{\mathbf3_a}
     (\Phi^\dagger\Phi)_{\mathbf3_a}\big]_{\mathbf1}
&=I_\Delta-I_1^2.
\label{eq:a4-triplet-square-contractions}
\end{align}
Their contributions can therefore be absorbed into the existing quartic couplings.

The invariant constructed from the symmetric and antisymmetric triplet contractions introduces an additional source of mixing between the real and imaginary components of $\Phi$. To retain a scalar spectrum with definite CP parities, we consider a scalar potential invariant under canonical CP~\cite{Holthausen2013}. In the real triplet basis adopted here, the canonical CP transformation is compatible with the $A_4$ representation of $\Phi$ and acts as $\Phi(x)\mapsto\Phi^*(x_P)$, where $x_P=(t,-\mathbf{x})$. The mixed triplet contraction is
\begin{align}
\big[(\Phi^\dagger\Phi)_{\mathbf3_s}
     (\Phi^\dagger\Phi)_{\mathbf3_a}\big]_{\mathbf1}
&=J-J^*=2i\operatorname{Im}J,\nonumber\\
J&=\Phi_1^2\Phi_3^{*2}+\Phi_2^2\Phi_1^{*2}+\Phi_3^2\Phi_2^{*2}.
\label{eq:a4-odd-invariant}
\end{align}
Under the canonical CP transformation, $J\mapsto J^*$, so the term proportional to $\operatorname{Im}J$ is forbidden by CP invariance, requiring $\eta=0$. Gauge invariance requires the dark scalar quartic terms to contain two $\Phi$ and two $\Phi^\dagger$ fields, yielding four independent Hermitian $A_4$ invariants from $\operatorname{Sym}^2\mathbf{3}=\mathbf{1}\oplus\mathbf{1}'\oplus\mathbf{1}''\oplus\mathbf{3}_s$~\cite{Varzielas2016}. With $\eta=0$, the most general renormalizable scalar potential consistent with the imposed symmetries can therefore be written as
\begin{align}
V(H,\Phi)={}&-\mu_H^2H^\dagger H+\lambda_H(H^\dagger H)^2
-\mu_\Phi^2I_1\nonumber\\
&+\lambda I_1^2+\lambda_AI_A+\kappa I_\Delta
+\lambda_{H\Phi}(H^\dagger H)I_1.
\label{eq:Vsel}
\end{align}
For $\eta=0$, the scalar potential is also invariant under arbitrary permutations of the three components of $\Phi$, enlarging the discrete flavor symmetry to $S_4$~\cite{Varzielas2016}.
In the limit $\kappa\to0$, the scalar potential and gauge interactions exhibit an enhanced global $U(1)^2$ symmetry, under which $\Phi_1\to\Phi_1$ and $\Phi_j\to e^{i\alpha_j}\Phi_j$ for $j=2,3$, after factoring out the common $U(1)_D$ gauge phase. A nonzero $\kappa$ breaks these relative phase symmetries and generates a mass splitting between the CP even and CP odd scalars after spontaneous symmetry breaking. Since radiative corrections cannot generate such a splitting in the limit $\kappa=0$, a small $\kappa$ is technically natural within the renormalizable model.

To break $U(1)_D$ while preserving residual stabilizing parities, we consider the vacuum alignment $\langle\Phi\rangle=v_\Phi(1,0,0)^T/\sqrt{2}$ and expand the scalar fields as
\begin{align}
\langle H\rangle
&=\frac{1}{\sqrt{2}}\begin{pmatrix}0\\v\end{pmatrix},
\qquad
\langle\Phi\rangle
=\frac{1}{\sqrt{2}}\begin{pmatrix}v_\Phi\\0\\0\end{pmatrix},
\nonumber\\
\Phi_1&=\frac{v_\Phi+h_\Phi+iG}{\sqrt{2}},
\nonumber\\
\Phi_j&=\frac{s_j+ia_j}{\sqrt{2}},
\qquad j=2,3.
\label{eq:vacuum}
\end{align}
Here, $G$ is the Goldstone mode absorbed by the dark gauge boson, while $h_\Phi$, $s_j$ and $a_j$ denote the scalar fluctuations around the aligned vacuum. The transformations $T^{-1}ST$ and $TST^{-1}$ reverse the sign of the vacuum, which can be compensated by the dark gauge rotation $e^{i\pi Q_D}$~\cite{GonzalezFelipe2014,IvanovNishi2015,Carrolo2022}. The residual transformations are
\begin{align}
P_2&=e^{i\pi Q_D}T^{-1}ST
=\operatorname{diag}(1,-1,1),\nonumber\\
P_3&=e^{i\pi Q_D}TST^{-1}
=\operatorname{diag}(1,1,-1).
\end{align}
The two residual parities $P_2$ and $P_3$ independently stabilize the lightest states in the two dark flavors~\cite{Arcadi2016,Boto2024}. A similar $Z_2\times Z_2$ residual symmetry arises from an axially aligned $S_4$ triplet~\cite{Varzielas:2025res}, whereas our realization involves a compensating dark gauge transformation. The vacuum also preserves the interchange symmetry $\Phi_2\leftrightarrow\Phi_3$, which enforces identical masses and couplings for the two flavors.

Each of the two residual parity sectors contains a pair of real scalars $s_j$ and $a_j$ with opposite CP parities. Their mass spectrum is determined by the quadratic expansion of the scalar potential around the aligned vacuum, with the contributions from $I_A$ and $I_\Delta$ given by
\begin{align}
I_A&\supset-\frac{v_\Phi^2}{4}\sum_{j=2,3}(s_j^2+a_j^2),\nonumber\\
I_\Delta&\supset\frac{v_\Phi^2}{2}\sum_{j=2,3}(s_j^2-a_j^2).
\label{eq:a4-odd-quadratic}
\end{align}
The stationary conditions of the scalar potential, $\partial V/\partial h=\partial V/\partial h_\Phi=0$ at the aligned vacuum, yield
\begin{align}
\mu_H^2&=\lambda_Hv^2+\frac{1}{2}\lambda_{H\Phi}v_\Phi^2,\nonumber\\
\mu_\Phi^2&=(\lambda+\lambda_A+\kappa)v_\Phi^2+\frac{1}{2}\lambda_{H\Phi}v^2.
\end{align}
Using these conditions, the masses of the dark scalars are obtained as
\begin{align}
m_{s_j}^2&=-\frac{3}{2}\lambda_Av_\Phi^2,\nonumber\\
m_{a_j}^2&=-\frac{3}{2}\lambda_Av_\Phi^2-2\kappa v_\Phi^2,\qquad j=2,3.
\label{eq:masses}
\end{align}
While $\lambda_A$ determines the common mass scale of the dark scalars, $\kappa$ controls their mass splitting through $m_{s_j}^2-m_{a_j}^2=2\kappa v_\Phi^2$. For $\kappa>0$, the lighter states $a_j$ constitute the ground states, while $s_j$ are their excited partners with a mass splitting of
\begin{equation}
\delta_j\equiv m_{s_j}-m_{a_j}
=\frac{2\kappa v_\Phi^2}{m_{s_j}+m_{a_j}}
\simeq\frac{\kappa v_\Phi^2}{m_\chi}.
\label{eq:delta}
\end{equation}
Throughout this work, we define the dark matter mass as $m_\chi\equiv m_{a_2}=m_{a_3}$, while the excited scalars have masses $m_{s_2}=m_{s_3}=m_\chi+\delta$. In the nearly degenerate limit $\delta\ll m_\chi$, all four dark scalars share approximately the same mass. We use $\chi$ to denote collectively the dark scalars $a_j$ and $s_j$.

In the scalar sector even under both residual parities, the Higgs portal induces mixing between the SM Higgs field $h$ and the radial dark scalar $h_\Phi$, with the mass matrix
\begin{equation}
\mathcal{M}_H^2=
\begin{pmatrix}
2\lambda_Hv^2 & \lambda_{H\Phi}vv_\Phi\\
\lambda_{H\Phi}vv_\Phi & 2(\lambda+\lambda_A+\kappa)v_\Phi^2
\end{pmatrix}.
\label{eq:cp-even-mass-matrix}
\end{equation}
The physical states $h_1$ and $h_2$ are obtained through the rotation
\begin{equation}
\begin{pmatrix}h_1\\h_2\end{pmatrix}
=
\begin{pmatrix}\cos\alpha&-\sin\alpha\\\sin\alpha&\cos\alpha\end{pmatrix}
\begin{pmatrix}h\\h_\Phi\end{pmatrix},
\end{equation}
with the mixing angle given by
\begin{equation}
\tan2\alpha=
\frac{2\lambda_{H\Phi}vv_\Phi}
{2(\lambda+\lambda_A+\kappa)v_\Phi^2-2\lambda_Hv^2}.
\end{equation}
We identify $h_1$ with the observed Higgs boson of mass $m_{h_1}\simeq125~\mathrm{GeV}$.

We next examine the stability of the aligned vacuum, which depends on the relative magnitudes and phases of the triplet components~\cite{Carrolo2022}. We write $\Phi_i=\sqrt{x_i}e^{i\theta_i}$ with $x_i=|\Phi_i|^2$. For $\lambda_A<0$ and $\kappa>0$, the quartic dark scalar potential can be written as
\begin{align}
V_\Phi^{(4)}
={}&(\lambda+\lambda_A+\kappa)I_1^2\nonumber\\
&+\sum_{i<j}x_ix_j
\left[3|\lambda_A|-4\kappa\sin^2(\theta_i-\theta_j)\right].
\end{align}
For $3|\lambda_A|>4\kappa$, the potential at fixed $I_1$ is minimized along the directions with only one nonzero triplet component. Combining the vacuum alignment condition with the positivity of the scalar mass matrix and boundedness of the quartic potential~\cite{Kannike2012}, we obtain the following sufficient conditions for a tree-level global minimum at the aligned stationary point with nonzero $v$ and $v_\Phi$
\begin{align}
\lambda_H&>0,\qquad \lambda+\lambda_A+\kappa>0,\nonumber\\
3|\lambda_A|&>4\kappa,\nonumber\\
4\lambda_H(\lambda+\lambda_A+\kappa)&>\lambda_{H\Phi}^2.
\label{eq:vacuumcriteria}
\end{align}
Together with $\lambda_A<0$ and $\kappa>0$, these conditions ensure that the scalar potential is bounded from below and that all physical scalar squared masses are positive.

Modulo the common $U(1)_D$ gauge phase, the aligned vacuum has three degenerate configurations, $\langle\Phi\rangle\propto(1,0,0)^T$, $(0,1,0)^T$ and $(0,0,1)^T$, related by the cyclic permutations generated by $T$~\cite{IvanovNishi2015}. In the regime where these are the isolated minima, the physical vacuum manifold is $\mathcal{M}_{\rm vac}\simeq A_4/K$, where $K=\{\mathbb{I},S,T^{-1}ST,TST^{-1}\}$ is the stabilizer of the vacuum modulo the gauge phase. Its three disconnected components, $|\pi_0(\mathcal{M}_{\rm vac})|=3$, allow domain walls to form between regions occupying different vacua~\cite{Fu2026}. We assume that inflation selects a single vacuum throughout the observable Universe and that reheating satisfies $T_{\max}<T_{\rm rest}$ without regenerating domain walls~\cite{Parry1999,Chung1999}, where $T_{\max}$ is the highest plasma temperature after inflation and $T_{\rm rest}$ is the temperature at which the flavor symmetry is thermally restored. Moreover, to preserve the standard thermal freeze-out picture, we assume that reheating ends before dark matter freeze-out~\cite{Giudice2001}, in contrast to the low-reheating scenario for dark photon portal dark matter~\cite{Han:2026reh}.

\section{Exothermic Scattering and Recoil Spectra}\label{sec:recoil}
The gauge interaction of the dark scalars takes the form $g_D V_\mu J_D^\mu$, with $J_D^\mu=\sum_{j=2,3}(s_j\partial^\mu a_j-a_j\partial^\mu s_j)$, allowing transitions between the ground and excited states. Diagonalizing the gauge kinetic and mass terms in the presence of hypercharge kinetic mixing~\cite{Curtin2015,Fabbrichesi2021} gives the leading interaction of the dark photon with SM particles,
\begin{equation}
\mathcal{L}_{\rm vis}
=e\epsilon V_\mu J_{\rm em}^\mu
+\epsilon g_Z\tan\theta_W
\frac{m_V^2}{m_Z^2-m_V^2}V_\mu J_Z^\mu,
\label{eq:darkphoton}
\end{equation}
where $\epsilon=\epsilon_Yc_W$, $g_Z=e/(s_Wc_W)$, and $J_{\rm em}^\mu$ is the electromagnetic current. We define the weak neutral current as $J_Z^\mu=J_3^\mu-s_W^2J_{\rm em}^\mu$, with $J_3^\mu=\sum_f\bar f_L\gamma^\mu T_3^f f_L$. For $m_V\ll m_Z$, the electromagnetic interaction dominates. To verify that direct $Z$ exchange does not alter this hierarchy at low momentum, we note that for a conserved SM current, the combined neutral current amplitude from $V$ and $Z$ exchange at first order in $\epsilon$ is given by~\cite{Liu:2017lpo}
\begin{equation}
\mathcal{M}_{D\to J_Z}
=
-\epsilon g_Dg_Z\tan\theta_W
\frac{q^2J_D^\mu J_\mu^Z}
{(q^2-m_V^2)(q^2-m_Z^2)}.
\label{eq:neutralcancel}
\end{equation}
The neutral current coefficient is therefore suppressed relative to the electromagnetic exchange coefficient by a factor of $Q^2/(c_W^2m_Z^2)$ in the low momentum limit, where $Q=|\mathbf{q}|$ and $q^2\simeq-Q^2$.

We therefore neglect the weak neutral current contribution to nuclear scattering. For exothermic scattering $s_j+A\to a_j+A$, the recoil energy is $E_R=Q^2/(2m_A)$ and the reduced mass is $\mu_{\chi A}=m_\chi m_A/(m_\chi+m_A)$ in the nearly degenerate limit. The minimum incident speeds for exothermic scattering and its endothermic reverse process are~\cite{Tucker2001,Graham2010}
\begin{align}
v_{\min,j}^{\rm exo}(E_R)
&=\frac{|m_AE_R/\mu_{\chi A}-\delta_j|}{\sqrt{2m_AE_R}},
\nonumber\\
v_{\min,j}^{\rm endo}(E_R)
&=\frac{m_AE_R/\mu_{\chi A}+\delta_j}{\sqrt{2m_AE_R}}.
\label{eq:vmin}
\end{align}
Unlike endothermic scattering, which requires $v\geq\sqrt{2\delta_j/\mu_{\chi A}}$, exothermic scattering has no kinematic velocity threshold. At a given incident speed $v$, the allowed recoil energy interval is bounded by
\begin{equation}
E_{R,j}^{\pm}(v)=
\frac{\mu_{\chi A}^2}{2m_A}
\left(\sqrt{v^2+\frac{2\delta_j}{\mu_{\chi A}}}\pm v\right)^2.
\label{eq:endpoints}
\end{equation}
In the limit $v\to0$, both endpoints approach the characteristic recoil energy $E_{R,j}^{\star}=m_\chi\delta_j/(m_\chi+m_A)$. Although $E_{R,j}^{\star}$ sets the characteristic recoil energy of the exothermic transition, the position of the spectral peak also depends on the halo velocity distribution, nuclear form factor and detector response.

The dominant contribution from dark photon exchange gives the differential cross section for exothermic scattering off a nucleus,
\begin{equation}
\frac{\dd\sigma_A^{s_j\to a_j}}{\dd E_R}
\simeq \frac{m_A}{2\pi v^2}
\left[\frac{g_De\epsilon Z_A}{m_V^2+Q^2}\right]^2 F_A^2(Q).
\label{eq:sigma}
\end{equation}
Here $Z_A$ is the nuclear charge number and $F_A(Q)$ is the Helm form factor with the Lewin--Smith parametrization~\cite{LewinSmith1996}. Summing over the excited states and target isotopes, the differential recoil rate per unit detector mass is given by~\cite{LewinSmith1996}
\begin{align}
\frac{\dd R}{\dd E_R}
={}&\rho_\chi\sum_{j=2,3}\frac{f_{s_j}}{m_{s_j}}
\sum_A\frac{w_A}{m_A}
\int_{|\mathbf{v}|\geq v_{\min,j,A}^{\rm exo}}
\dd^3v\,f_{\rm lab}(\mathbf{v})v
\frac{\dd\sigma_A^{s_j\to a_j}}{\dd E_R}\nonumber\\
\simeq{}&
\frac{\rho_\chi}{m_\chi}
\sum_{j=2,3}f_{s_j}\sum_A
\frac{w_A}{2\pi}F_A^2(Q)
\eta(v_{\min,j,A}^{\rm exo})\nonumber\\
&\times\left[\frac{g_De\epsilon Z_A}{m_V^2+Q^2}\right]^2.
\label{eq:rate}
\end{align}
Here $f_{s_j}=\rho_{s_j}/\rho_\chi$ is the local mass fraction of the excited state, assumed to equal $\Omega_{s_j}/\Omega_\chi$, and $w_A$ is the natural isotopic mass fraction. The mean inverse speed $\eta(v_{\min})=\int_{|\mathbf{v}|\geq v_{\min}}\dd^3v\,f_{\rm lab}(\mathbf{v})/|\mathbf{v}|$ is evaluated in the standard halo model and averaged over the Earth's annual motion~\cite{LZ2026,DiMauro2026,Yuan2026}. We adopt $v_0=238~\mathrm{km\,s^{-1}}$, $v_{\rm esc}=544~\mathrm{km\,s^{-1}}$, $\rho_\chi=0.3~\mathrm{GeV\,cm^{-3}}$, and a laboratory speed $v_{\rm lab}$ with an annual mean of $250.2~\mathrm{km\,s^{-1}}$ and a modulation amplitude of $14.9~\mathrm{km\,s^{-1}}$.

To compare the recoil signal near the candidate with events outside this region, we consider the low energy and candidate windows adopted by Delepine and Khalil~\cite{DelepineKhalil2026} and define $N_L$ and $N_C$ as the expected counts in the reconstructed energy windows of $14$--$225$ and $225$--$271~\mathrm{keV}$, respectively. The expected count in the separate $S1$--$S2$ screening sideband is denoted by $N_{\rm SB}$~\cite{LZ2026,Dent2026}. Following Newstead and Dent~\cite{NewsteadDentEfficiency2026}, we model the detector response using the EFT2024 configuration of NEST, the Noble Element Simulation Technique~\cite{Szydagis2021NEST}. Using their publicly available simulation code and response data, we construct the effective acceptance probabilities $K_B$ for $B=L,C,\mathrm{SB}$. The kernels $K_L$ and $K_C$ account for signal selection and migration into the corresponding reconstructed energy windows, while $K_{\rm SB}$ accounts for the $S1$--$S2$ sideband selection. An overall analysis acceptance of $0.96$ is adopted, following the treatment of the high energy sideband in Ref.~\cite{Sheikh2026}. With the LZ exposure of $\mathcal E=2.84~\mathrm{tonne\,yr}$~\cite{LZ2026}, the expected event count for selection $B$ is~\cite{LewinSmith1996,NewsteadDentEfficiency2026}
\begin{equation}
N_B=\mathcal{E}\int\dd E_R\,K_B(E_R)\frac{\dd R}{\dd E_R}.
\label{eq:counts}
\end{equation}
We use these event counts without performing a full LZ likelihood analysis.

\begin{figure*}[t]
\centering
\includegraphics[width=0.94\textwidth]{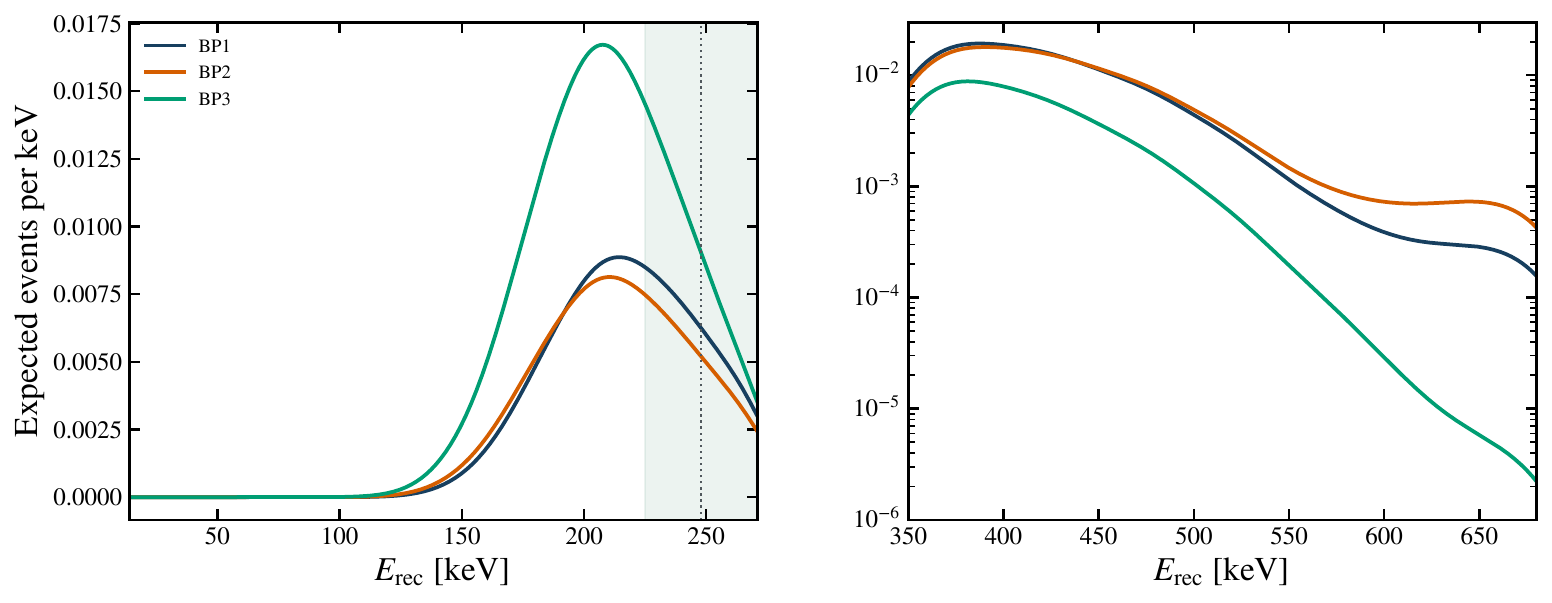}
\caption{Xenon recoil spectra for BP1--BP3 at the normalizations listed in Table~\ref{tab:recoilbench}. The shaded region in the left panel denotes the $225$--$271\,\mathrm{keV}$ candidate window, and the vertical line marks the $248\,\mathrm{keV}$ LZ candidate. The right panel shows the reconstructed energy spectra of events passing the $S1$--$S2$ sideband selection over $350$--$680\,\mathrm{keV}$.}
\label{fig:recoil}
\end{figure*}

Figure~\ref{fig:recoil} shows the reconstructed recoil spectra for the benchmark points listed in Table~\ref{tab:recoilbench}. BP3 has the largest mass splitting but gives the lowest characteristic recoil energy owing to its smaller dark matter mass. After accounting for the halo velocity distribution, nuclear form factor and detector response, the three reconstructed spectra peak at similar energies, with the LZ candidate lying on the higher energy side of the peaks. For these benchmarks, the endothermic transitions in xenon are kinematically forbidden by $v_{\rm th}\equiv\sqrt{2\delta_j/\mu_{\chi A}}>v_{\max}\equiv v_{\rm esc}+v_{\rm lab}$, leaving exothermic scattering as the only accessible inelastic process. At $E_R=248~\mathrm{keV}$, BP3 requires a minimum incident speed of approximately $234~\mathrm{km\,s^{-1}}$, compared with $379$ and $408~\mathrm{km\,s^{-1}}$ for BP1 and BP2. Its lower minimum speed enhances the velocity integral in Eq.~\eqref{eq:rate}, and its smaller dark matter mass increases the local number density. BP3 thus yields $N_C=0.415$, compared with $0.281$ and $0.236$ for BP1 and BP2. At fixed masses and excited state abundances, the candidate yield scales as $N_C\propto(g_D\epsilon)^2$, while the recoil spectrum and event count ratios remain unchanged. The overall recoil rate, however, also depends on the surviving abundance of the excited states, which is determined by their thermal evolution.

\begin{table*}[t]
\begin{ruledtabular}
\begin{tabular}{lccc}
Quantity & BP1 & BP2 & BP3\\
$m_\chi\,(\mathrm{GeV})$ & 128.5 & 249.9 & 74.4\\
$\delta\,(\mathrm{keV})$ & 794 & 704 & 847\\
$m_V\,(\mathrm{GeV})$ & 1.84 & 2.89 & 1.72\\
$m_{h_2}\,(\mathrm{GeV})$ & 138.9 & 282.6 & 133.7\\
$v_\Phi\,(\mathrm{GeV})$ & 680 & 972 & 1215\\
$g_D$ & $2.70\times10^{-3}$ & $2.97\times10^{-3}$ & $1.42\times10^{-3}$\\
$|\epsilon|$ & $9.02\times10^{-5}$ & $2.84\times10^{-4}$ & $8.52\times10^{-5}$\\
$\lambda_{H\Phi}$ & 0 & $2.25\times10^{-3}$ & 0\\
$\Omega_\chi h^2$ & 0.120 & 0.117 & 0.120\\
$N_C$ & 0.281 & 0.236 & 0.415\\
\end{tabular}
\end{ruledtabular}
\caption{Benchmark parameters and corresponding predictions after imposing the high energy sideband constraint.}
\label{tab:recoilbench}
\end{table*}

\section{Thermal Relic Abundance}\label{sec:thermal}
For the small kinetic mixing considered above, dark photon decays and inverse decays can maintain thermal contact with the SM bath~\cite{BerlinSeaQuest2018,DvorkinPlasma2019}. At $T=m_\chi/10$, the thermally averaged dark photon decay rate satisfies $\Gamma_V/H\simeq 5\times10^4\text{--}2\times10^5$ for the benchmark points. We therefore treat the dark photon as a species in thermal equilibrium with the SM bath in the relic abundance calculations. To track the evolution of the dark scalars, we use the comoving abundance $Y_i=n_i/s$ and $x=m_\chi/T$, where $s$ denotes the entropy density. Annihilation changes the total dark matter abundance, whereas conversions such as $s_js_j\leftrightarrow a_ja_j$ and $s_je^\pm\leftrightarrow a_je^\pm$ change the relative abundances of the ground and excited states. The total abundance and the excited state mass fraction are defined as
\begin{equation}
Y_{\rm tot}=\sum_{j=2,3}(Y_{a_j}+Y_{s_j}),\qquad f_s=\frac{m_s\sum_{j=2,3}Y_{s_j}}
{\sum_{j=2,3}(m_aY_{a_j}+m_sY_{s_j})},
\label{eq:Yflavors}
\end{equation}
where $m_a$ and $m_s$ are the common masses of the ground and excited states, respectively. For $\delta\ll m_\chi$, the present relic abundance is $\Omega_\chi h^2\simeq m_\chi s_0Y_{\rm tot}(t_0)/(\rho_c/h^2)$, where $s_0$ and $\rho_c$ are the present entropy and critical densities. For flavor symmetric initial conditions, the identical masses and couplings give $Y_{a_2}=Y_{a_3}=Y_a$ and $Y_{s_2}=Y_{s_3}=Y_s$, with $Y_{\rm tot}=2(Y_a+Y_s)$. The residual parities forbid annihilation of particles from different dark flavors into $VV$ and $h_2h_2$. Since annihilation into SM particles and coannihilation $a_js_j\to Vh_2$ are subdominant, retaining the dominant annihilation channels, the evolution of the total dark matter abundance is given by~\cite{Griest1991,Gondolo1991}
\begin{equation}
\begin{aligned}
\frac{\dd Y_{\rm tot}}{\dd x}
&\simeq-\frac{2s}{x\widetilde H}\Bigl\{
 \bigl(\langle\sigma v\rangle_{aa\to VV}+\langle\sigma v\rangle_{aa\to h_2h_2}\bigr)
 \bigl[Y_a^2-(Y_a^{\rm eq})^2\bigr]\\
&\qquad\qquad+
 \bigl(\langle\sigma v\rangle_{ss\to VV}+\langle\sigma v\rangle_{ss\to h_2h_2}\bigr)
 \bigl[Y_s^2-(Y_s^{\rm eq})^2\bigr]\Bigr\}.
\end{aligned}
\label{eq:BE-total}
\end{equation}
Here $\widetilde{H}=H[1+(T/3g_{*s})\dd g_{*s}/\dd T]^{-1}$, with $g_{*s}$ denoting the effective entropy degrees of freedom. In addition to the dominant channels included in Eq.~\eqref{eq:BE-total}, we account for annihilation into SM particles and coannihilation $a_js_j\to Vh_2$ in the numerical calculation. During chemical freeze-out, scattering with thermal dark photons maintains kinetic equilibrium. The momentum-transfer rate~\cite{Binder:2017rgn} is estimated to satisfy $\gamma_{\chi V}/H\simeq 4.3\times10^4$--$8.6\times10^6$ at $x=25$ for the benchmark points.

The relative abundances of the ground and excited states depend on the conversion rates compared with the Hubble expansion rate $H$~\cite{AnAxionLZ2026}. The relevant rates for excitation through electron scattering and de-excitation through dark matter pair conversions are
\begin{align}
\Gamma_{\rm exc}
&=\sum_{b=e^-,e^+}n_b^{\rm eq}
\langle\sigma v\rangle_{a_jb\to s_jb},
\nonumber\\
\Gamma_{\rm same}
&=\frac{1}{n_s}\sum_{j=2,3}n_{s_j}^2
\langle\sigma v\rangle_{s_js_j\to a_ja_j},
\nonumber\\
\Gamma_{\rm cross}
&=\frac{1}{n_s}
\biggl[
\sum_{j=2,3}n_{s_j}^2
\langle\sigma v\rangle_{s_js_j\to a_ka_k}
\nonumber\\
&\qquad
+2n_{s_2}n_{s_3}
\langle\sigma v\rangle_{s_2s_3\to a_2a_3}
\biggr],
\end{align}
where $n_s=n_{s_2}+n_{s_3}$ and $k=5-j$. 

\begin{figure}[!htbp]
\centering
\includegraphics[width=0.49\linewidth]{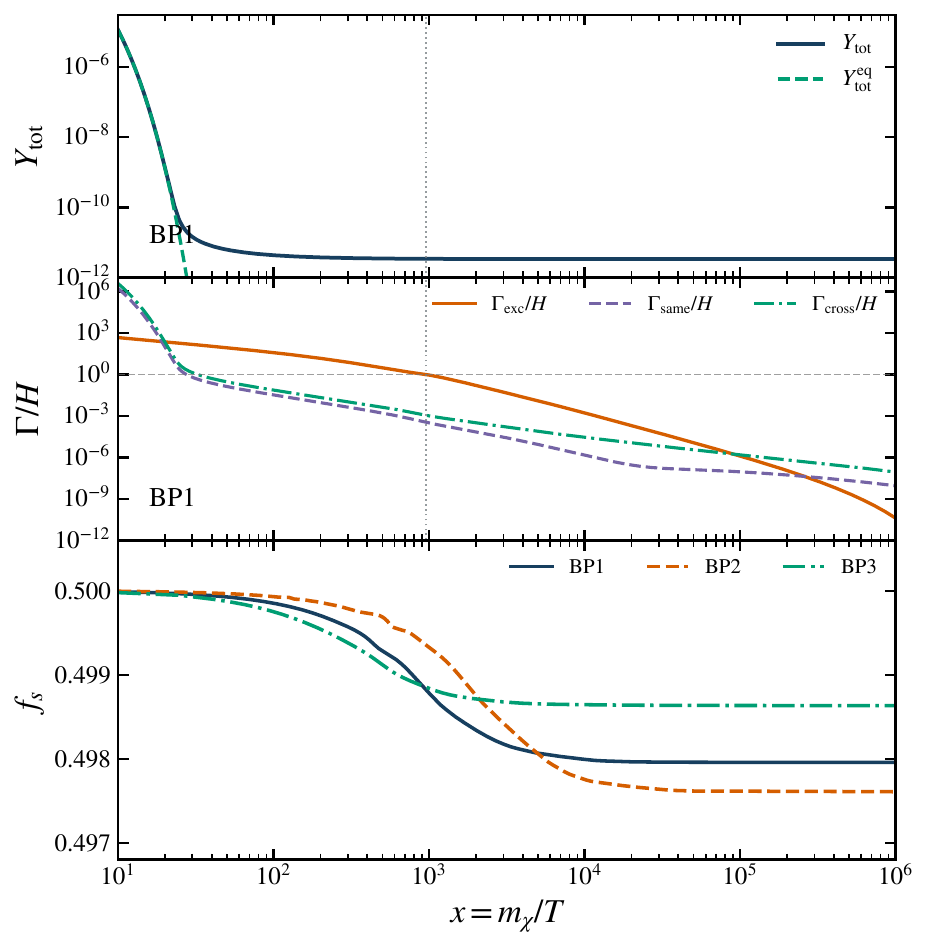}\hfill
\includegraphics[width=0.49\linewidth]{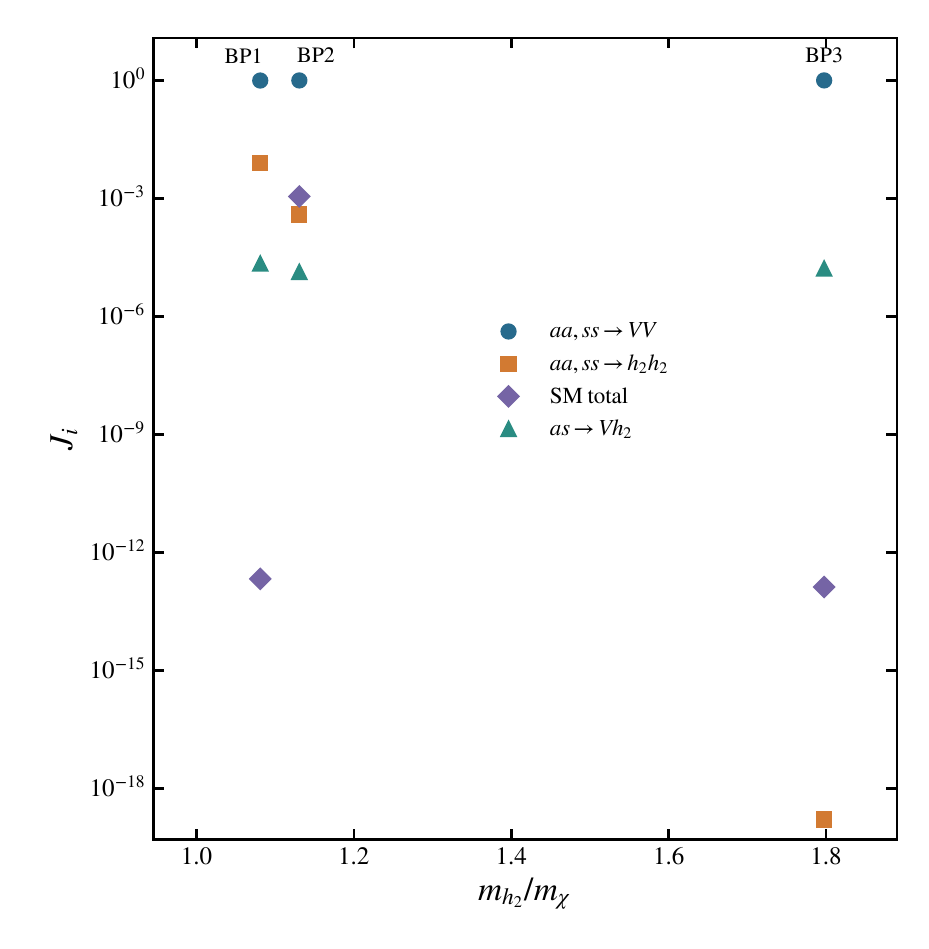}
\caption{Thermal evolution and relative annihilation channel contributions for the benchmark points in Table~\ref{tab:recoilbench}. Left: total yield and conversion rates for BP1, and excited-state mass fractions for BP1--BP3. The horizontal dashed line denotes $\Gamma/H=1$, and the vertical dotted line indicates the crossing of the electron-induced excitation rate. Right: relative annihilation contributions $J_i$ after chemical freeze-out for different values of $m_{h_2}/m_\chi$.}
\label{fig:four_state}
\end{figure}

The left panels of Fig.~\ref{fig:four_state} show that chemical freeze-out occurs around $x\simeq20$--$30$, where $\Gamma_{\rm same}/H$ and $\Gamma_{\rm cross}/H$ also drop below unity before declining slowly as the dark matter density is diluted, with $n_\chi/H\propto a^{-1}$ during radiation domination. Meanwhile, scattering with electrons and positrons keeps $\Gamma_{\rm exc}/H>1$ until $x\sim10^3$ for BP1, with similar decoupling scales for BP2 and BP3. The excitation rate subsequently drops exponentially once $T$ falls below $m_e$. All conversion processes therefore decouple while the temperature is still well above the mass splitting, $T\gg\delta$, leaving excited state mass fractions of $f_s=0.4980$, $0.4976$, and $0.4986$ for BP1, BP2 and BP3, respectively. After conversion decoupling, further depletion of the excited states is suppressed by cosmological expansion. For a homogeneous dark matter distribution, $n_\chi\propto a^{-3}$, while the photon contribution $H_\gamma\propto a^{-2}$ provides a lower bound on the Hubble expansion rate. Taking $n_\chi$ as an upper bound on the initial particle densities and accounting for the depletion of at most two excited particles per reaction, we obtain an integrated bound on the excited state depletion rate $\Gamma_{\rm dep}$
\begin{equation}
\int_t^\infty\Gamma_{\rm dep}(t')\,\dd t'
\leq\frac{2n_\chi(t)}{H_\gamma(t)}(2S_{\rm same}+S_{\rm mixed}),
\label{eq:late-conv-bound}
\end{equation}
where $S_{\rm same}$ and $S_{\rm mixed}$ are the upper bounds on $\sigma v_{\rm rel}$ for $s_js_j\to a_ka_k$ and $s_2s_3\to a_2a_3$ at $v_{\rm rel}\leq0.1$, respectively. The factor of two multiplying $S_{\rm same}$ accounts for the two possible final state flavors. Since $n_\chi/H_\gamma\propto a^{-1}$, the efficiency of conversion continues to decrease as the Universe expands. At $x=10^6$, the upper bounds in Eq.~\eqref{eq:late-conv-bound} are $9.6\times10^{-3}$, $1.4\times10^{-2}$ and $6.7\times10^{-4}$ for BP1, BP2 and BP3, respectively. The small conversion bounds and long radiative lifetimes therefore allow a substantial excited state abundance to survive until the present epoch in the homogeneous Universe. The surviving excited state fraction $f_s\simeq0.498$ enters the exothermic recoil rate in Eq.~\eqref{eq:rate}, without invoking additional excitation through Galactic dark matter self-scattering~\cite{XingLZ2026}.

The resulting relic abundances for all three benchmark points are close to the observed value of $\Omega_\chi h^2\simeq0.120$~\cite{Planck2018}. The relative contributions of the annihilation channels after chemical freeze-out at $x_f=m_\chi/T_f$ are shown in the right panel of Fig.~\ref{fig:four_state} and are defined by
\begin{equation}
J_i=
\frac{\displaystyle\int_{x_f}^{\infty}\dd x\,
  \frac{s}{x\widetilde H}\langle\sigma v\rangle_{\mathrm{eff},i}}
{\displaystyle\int_{x_f}^{\infty}\dd x\,
  \frac{s}{x\widetilde H}\langle\sigma v\rangle_{\mathrm{eff}}}.
\label{eq:postfreeze-channel-fractions}
\end{equation}
Here $T_f$ denotes the chemical freeze-out temperature. The dominance of the $VV$ channel despite the small gauge coupling $g_D\sim10^{-3}$ arises from the longitudinal contribution, which depends on $g_D/m_V=1/v_\Phi$. The contribution from $h_2h_2$ is sensitive to the mass ratio $m_{h_2}/m_\chi$ due to the thermal suppression factor $e^{-2x(m_{h_2}/m_\chi-1)}$. This suppression is particularly pronounced for BP3 with $m_{h_2}/m_\chi\simeq1.8$, compared with $1.08$ and $1.13$ for BP1 and BP2, respectively. Annihilation into SM particles is suppressed by the small portal couplings. Explicit expressions for the leading $VV$ and $h_2h_2$ annihilation cross sections are given in Appendix~\ref{app:annihilation}.

\FloatBarrier

\section{Phenomenological Results and Constraints}\label{sec:constraints}

\subsection{Elastic Scattering and Higgs Portal Constraints}
\begin{figure}[!htbp]
\centering
\includegraphics[width=0.49\textwidth]{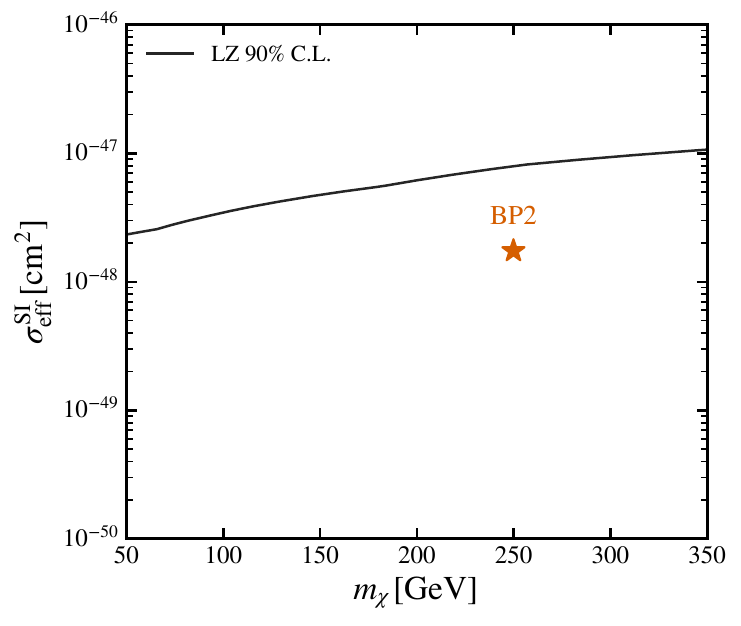}
\caption{Effective SI cross section of BP2 and the observed power-constrained LZ upper limit at $90\%$ confidence~\cite{LZ2025}.}
\label{fig:six_si}
\end{figure}

While exothermic scattering is mediated by the dark photon, elastic scattering off nucleons proceeds at tree level through $h_1$ and $h_2$ exchange. The relevant trilinear interactions follow from the scalar potential as $V\supset(g_hh+g_i h_\Phi)i_j^2/2$, where $g_h=\lambda_{H\Phi}v$ and $g_{a,s}=(2\lambda-\lambda_A\mp2\kappa)v_\Phi$ for $i=a,s$ and $j=2,3$. Using the effective Higgs coupling to nucleons $f_Nm_N/v$~\cite{Hoferichter2017}, the reduced scattering amplitude at zero momentum transfer is
\begin{equation}
\mathcal A_i(0)=\frac{f_Nm_N}{v}\left[
\frac{\cos\alpha(g_h\cos\alpha-g_i \sin\alpha)}{m_{h_1}^2}
+\frac{\sin\alpha(g_h\sin\alpha+g_i \cos\alpha)}{m_{h_2}^2}\right].
\label{eq:elastic}
\end{equation}
The mass relation $g_i v_\Phi=m_{h_1}^2\sin^2\alpha+m_{h_2}^2\cos^2\alpha+2m_i^2$ gives $\mathcal A_i(0)=-2f_Nm_N\lambda_{H\Phi}m_i^2/(m_{h_1}^2m_{h_2}^2)$. The per-nucleon cross section is
\begin{equation}
\sigma_{iN}^{\rm SI}
=\frac{\mu_{iN}^2}{4\pi m_i^2}|\mathcal A_i(0)|^2
=\frac{\mu_{iN}^2f_N^2m_N^2\lambda_{H\Phi}^2m_i^2}{\pi m_{h_1}^4m_{h_2}^4}.
\label{eq:relic_si_identity}
\end{equation}
Here $\mu_{iN}=m_i m_N/(m_i+m_N)$, and we adopt $f_N=0.30$ and $m_N=0.939\,\mathrm{GeV}$. At fixed nonzero masses and Higgs portal coupling, the scalar mass relation used in Eq.~\eqref{eq:relic_si_identity} precludes the zero-momentum cancellation that occurs in pseudo-Nambu--Goldstone dark matter~\cite{Gross2017}. For nearly degenerate states, the elastic recoil kinematics are essentially identical and the effective cross section is
\begin{equation}
\sigma_{\rm eff}^{\rm SI}\simeq(1-f_s)\sigma_{aN}^{\rm SI}+f_s\sigma_{sN}^{\rm SI}.
\label{eq:effective_elastic_si}
\end{equation}
The tree-level elastic cross sections vanish for BP1 and BP3 with $\lambda_{H\Phi}=0$. For BP2, the nonzero Higgs portal coupling $\lambda_{H\Phi}\simeq2.25\times10^{-3}$ gives $\sigma_{\rm eff}^{\rm SI}\simeq1.7\times10^{-48}~\mathrm{cm^2}$, below the LZ upper limit shown in Fig.~\ref{fig:six_si}. Equation~\eqref{eq:relic_si_identity} gives $\sigma_{\rm eff}^{\rm SI}\propto\lambda_{H\Phi}^2/m_{h_2}^4$ at fixed dark matter mass, so a heavier $h_2$ relaxes the LZ bound on $|\lambda_{H\Phi}|$. 

In the parameter scan, we require $\sigma_{\rm eff}^{\rm SI}$ to lie below the LZ $90\%$ C.L. upper limit at the corresponding dark matter mass~\cite{LZ2025}. Higgs measurements independently constrain the same portal coupling. Based on ATLAS measurements~\cite{ATLASHiggs2022,ATLASInvisible2023}, we require the visible Higgs signal strength $\mu_{\rm vis}\geq0.9324$ and the normalized invisible Higgs signal rate $\mu_{\rm inv}<0.107$. In particular, for $m_\chi<m_{h_1}/2$, we also impose the constraints from invisible Higgs decays into dark scalar pairs. For BP2, the Higgs portal coupling $\lambda_{H\Phi}\simeq2.25\times10^{-3}$ satisfies both the Higgs and LZ constraints.

\FloatBarrier

\subsection{Dark Photon Phenomenology and Complementary Constraints}\label{sec:decay}
The vector portal responsible for exothermic scattering also mediates the decay of the excited states. Below the electron-pair threshold, $s_j\to a_je^+e^-$ is closed and the neutral-current cancellation in Eq.~\eqref{eq:neutralcancel} suppresses the neutrino channel. In contrast to the $U(1)_{B-L}$ scenario studied in Ref.~\cite{Dai2026BL}, the suppressed neutrino decay channel allows a longer excited state lifetime, while photon observations constrain the radiative transition. Current conservation forbids single real photon emission between the two spin zero states. Unlike the scalar mediated transitions studied in Refs.~\cite{RoyZupan2026,GhorbaniLZ2026}, the two photon amplitude vanishes at leading order in our vector portal by Furry's theorem. The leading visible decay is $s_j\to a_j+3\gamma$ through a virtual dark photon and an electron loop~\cite{Krnjaic2025,McDermott2018}. In the Euler--Heisenberg limit, $\Gamma_{3\gamma}^{(j)}\propto g_D^2\epsilon^2\alpha_{\rm em}^4\delta_j^{13}/(m_V^4m_e^8)$.
At small $\delta_j$, the strong suppression of the decay width gives the excited states cosmologically long radiative lifetimes. Near the electron-pair threshold we include the electron-loop enhancement in the heavy-scalar limit~\cite{Krnjaic2025}. The continuous photon spectrum extends up to $E_\gamma\simeq\delta$ and can be constrained by INTEGRAL/SPI observations~\cite{Linden2025,Calore2023,Laha2020}. For a spatially uniform excited-state fraction and identical mass spectra in the two flavor sectors, the differential photon flux from $\Delta\Omega$ is
\begin{equation}
\frac{\dd\Phi_\gamma}{\dd E_\gamma}
=\frac{Df_s\Gamma_{3\gamma}}{4\pi m_\chi}
\frac{\dd N_\gamma}{\dd E_\gamma}.
\label{eq:flux}
\end{equation}
Here $\dd N_\gamma/\dd E_\gamma$ is normalized to three photons per decay, and $D=\int_{\Delta\Omega}\dd\Omega\int_{\rm los}\dd\ell\,\rho_\chi(\ell,\Omega)$ is the line-of-sight dark-matter density integral. For the NFW halo profile, we adopt $D=9.0\times10^{22}~\mathrm{GeV\,cm^{-2}}$ as in the INTEGRAL/SPI analysis~\cite{Krnjaic2025}. The two flavors share the same mass spectrum, so $N_C=(g_D\epsilon)^2 f_s\mathcal I$ and $\Gamma_{3\gamma}=(g_D\epsilon)^2\mathcal G$, with kernels $\mathcal I$ and $\mathcal G$ given in Appendix~\ref{app:decay}. The photon flux can therefore be expressed in terms of the nuclear recoil yield as~\cite{Deka2026}
\begin{equation}
\frac{\dd\Phi_\gamma}{\dd E_\gamma}
=\frac{D\,N_C}{4\pi m_\chi}
\frac{\mathcal G}{\mathcal I}\frac{\dd N_\gamma}{\dd E_\gamma}.
\label{eq:eliminate2}
\end{equation}

For a fixed mass spectrum and a spatially uniform excited state fraction, the ratio of the photon flux to the candidate yield is independent of $g_D\epsilon$ and $f_s$. The approximate SPI flux limit therefore bounds the exothermic recoil yield even when the kinetic mixing is varied.

\begin{figure}[!htbp]
\centering
\includegraphics[width=\textwidth]{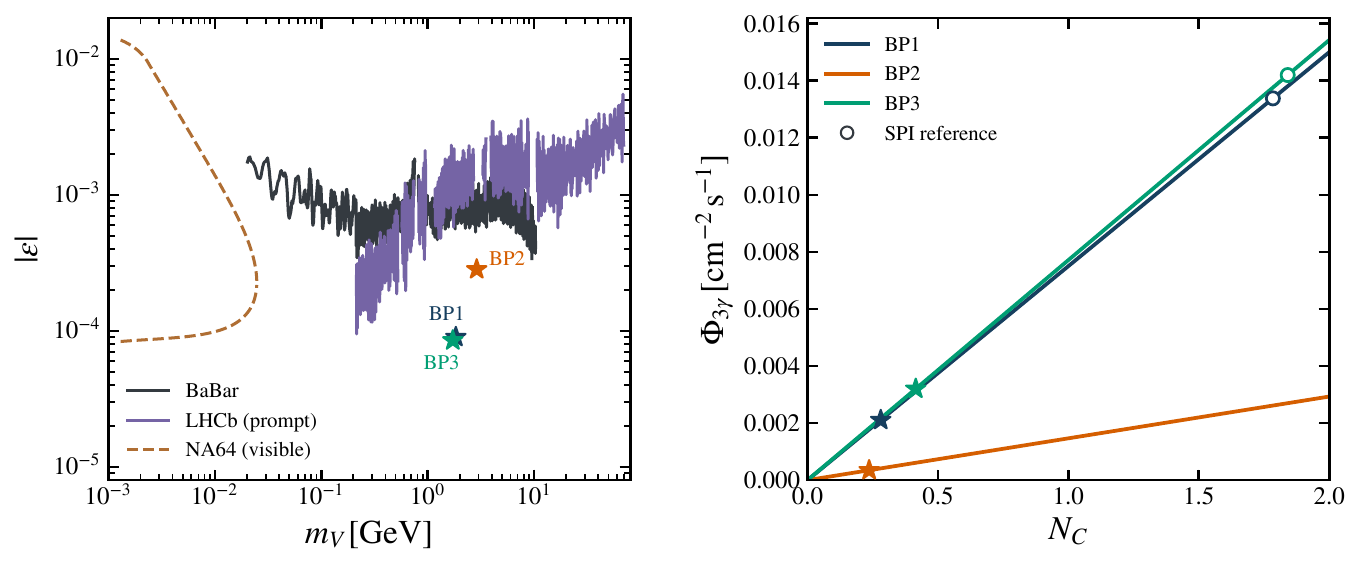}
\caption{Left: Visible dark photon limits from BaBar, LHCb and NA64, together with BP1--BP3~\cite{BaBar2014,LHCb2020,NA64Visible2020}. Right: Integrated three photon flux versus the expected xenon recoil count $N_C$ for $D=9.0\times10^{22}~\mathrm{GeV\,cm^{-2}}$. Stars denote the benchmark predictions and open circles indicate the approximate SPI upper limits adopted from the fermionic transition~\cite{Krnjaic2025}.}
\label{fig:vector-spi}
\end{figure}

BP1--BP3 are consistent with the applicable visible dark photon limits shown in the left panel of Fig.~\ref{fig:vector-spi}~\cite{BaBar2014,LHCb2020,NA64Visible2020}. With $m_V=g_Dv_\Phi$, a gauge coupling of order $10^{-3}$ gives a GeV-scale dark photon for $v_\Phi\sim1~\mathrm{TeV}$. Meanwhile, the invisible decay $V\to a_js_j$ is kinematically forbidden because $m_V<m_a+m_s$, rendering invisible dark photon searches~\cite{BaBar2017,NA642023} inapplicable and leaving visible searches as the relevant bounds.

The relation between the recoil yield and the radiative signal is illustrated in the right panel of Fig.~\ref{fig:vector-spi}, with integrated three photon fluxes of $7.497\times10^{-3}$, $1.464\times10^{-3}$, and $7.710\times10^{-3}~\mathrm{cm^{-2}\,s^{-1}}$ for BP1, BP2 and BP3, respectively, at $N_C=1$. The smaller mass splitting of BP2 suppresses its photon signal, although the flux at fixed $N_C$ also depends on the recoil kinematics through $\mathcal{G}/\mathcal{I}$. We quantify the SPI constraint by
\begin{equation*}
R_{\rm SPI}=\frac{\Phi_{3\gamma}}{\Phi_{3\gamma}^{\max}}=\frac{2f_s(m_\chi\tau_{3\gamma})_{\min}}{m_\chi\tau_{3\gamma}},
\end{equation*}
where $(m_\chi\tau_{3\gamma})_{\min}$ is the SPI lower limit on $m_\chi\tau_{3\gamma}$ for fermionic dark matter transitions obtained in Ref.~\cite{Krnjaic2025}. The factor of two accounts for the excited-state fraction $f_s=1/2$ assumed in the SPI analysis. Using this reference limit, we find approximate upper values of $N_C\simeq1.784$ and $1.841$ for BP1 and BP3, respectively, whereas for BP2 the SPI bound lies well above $N_C=2$.

\FloatBarrier

\subsection{Viable Parameter Space and Recoil Predictions}\label{sec:parameter-space}
The scan ranges of $m_\chi$ and $\delta$ are motivated by the characteristic recoil energy $E_R^\star=m_\chi\delta/(m_\chi+m_A)$ and the high energy recoil reported by LZ~\cite{LZ2026}. The upper limit of $\delta=1010~\mathrm{keV}$ is chosen below the electron pair threshold $2m_e$ to forbid the decay $s_j\to a_je^+e^-$. The dark photon mass is restricted to the GeV range, maintaining the hierarchy $m_V\ll m_\chi$, while the range of $m_{h_2}/m_\chi$ covers both sides of the kinematic threshold for annihilation into $h_2h_2$. Direct detection and Higgs measurements motivate small values of $\lambda_{H\Phi}$. We use the following parameter ranges in the analysis
\begin{equation}
\begin{aligned}
m_\chi &\in [50,1000]~\mathrm{GeV},
& \delta &\in [500,1010]~\mathrm{keV},\\
m_V &\in [0.8,4]~\mathrm{GeV},
& \frac{m_{h_2}}{m_\chi} &\in [0.3,3.5],\\
\lambda_{H\Phi} &\in [10^{-4},0.01],
& v_\Phi &\in [0.3,30]~\mathrm{TeV}.
\end{aligned}
\label{eq:scan_ranges}
\end{equation}
These ranges give $g_D=m_V/v_\Phi\lesssim1.3\times10^{-2}$, keeping the model in the weakly gauged $U(1)_D$ regime.
We impose the vacuum stability and alignment conditions in Eq.~\eqref{eq:vacuumcriteria}, require the magnitudes of all scalar quartic couplings to be smaller than $4\pi$, and restrict the scalar mixing to $|\sin\alpha|<0.1$.

To accommodate the relic abundance measured by Planck~\cite{Planck2018}, we retain points with $0.11\leq\Omega_\chi h^2\leq0.13$. The parameter points are further subject to the elastic scattering and Higgs constraints discussed above, as well as the recoil spectrum criteria introduced below. We use the effective Boltzmann equation for the total abundance in the parameter scan. Rather than scanning $\epsilon$ independently, we calculate the thermal evolution at $\epsilon_{\rm ref}=10^{-5}$ and determine the allowed recoil yield from the SPI and BaBar limits~\cite{Krnjaic2025,BaBar2014}, with BaBar providing the dominant collider bound for $m_V\in[0.8,4]~\mathrm{GeV}$. As a cross-check, solving the coupled Boltzmann equations for all four scalars at selected parameter points gives relic abundances that differ from the effective equation results by at most $0.27\%$. For fixed masses and excited state abundances, the candidate yield $N_C$ in this scan is evaluated at $\epsilon_{\max}$ as
\begin{equation}
\begin{aligned}
\epsilon_{\max}
&=\min\{\epsilon_{\rm SPI},\epsilon_{\rm BaBar}\},\\
N_C
&=N_C(\epsilon_{\max})=N_C(\epsilon_{\rm ref})
\left(\frac{\epsilon_{\max}}{\epsilon_{\rm ref}}\right)^2.
\end{aligned}
\label{eq:region_cap}
\end{equation}
Here $\epsilon_{\rm BaBar}$ denotes the upper limit on kinetic mixing from BaBar. We restrict the predicted photon flux to less than half of the approximate SPI upper limit and determine $\epsilon_{\rm SPI}$ from $R_{\rm SPI}=0.5$. 

\begin{figure*}[t]
\centering
\includegraphics[width=0.98\textwidth]{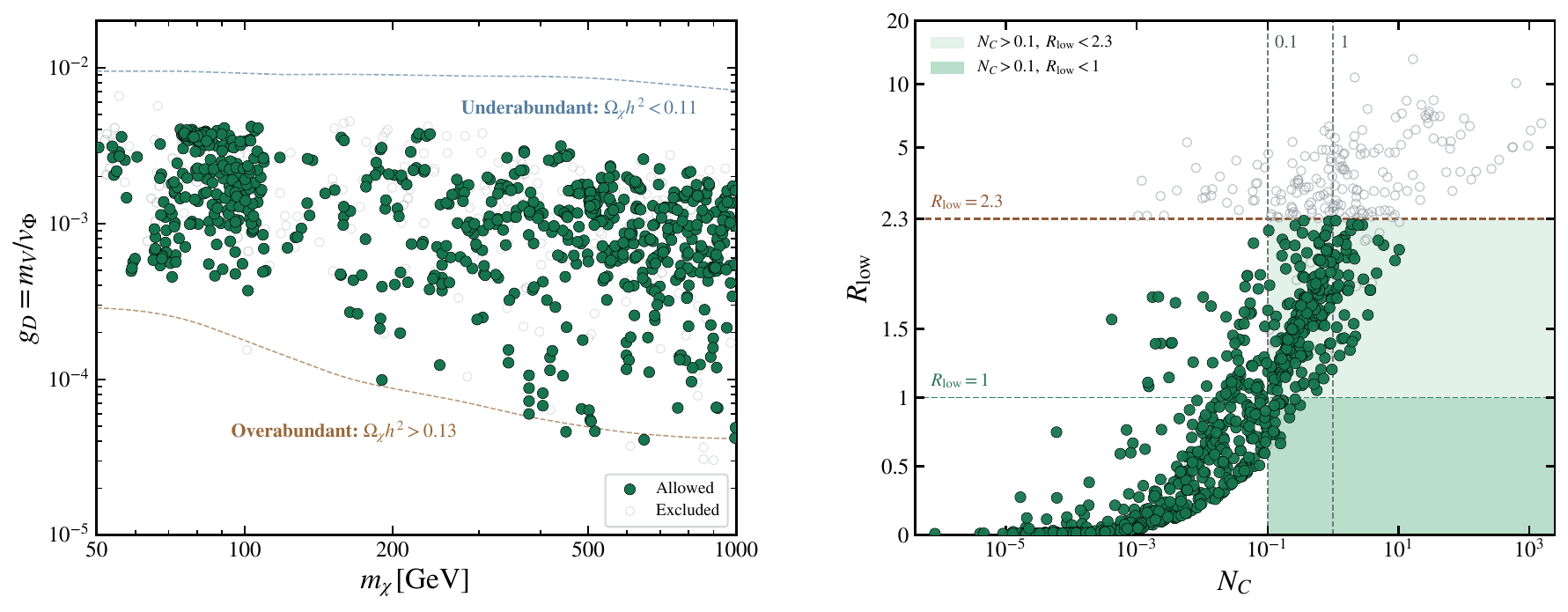}
\caption{The left panel shows the dark gauge coupling $g_D$ versus dark matter mass $m_\chi$. The right panel shows the low energy recoil ratio $R_{\rm low}$ versus $N_C$ before imposing the high energy sideband constraint. Filled and open circles denote allowed and excluded points, respectively. The horizontal dashed lines in the right panel indicate $R_{\rm low}=1$ and $2.3$.}
\label{fig:six_gd}
\end{figure*}

The left panel of Fig.~\ref{fig:six_gd} shows the distribution of the scanned points in the $m_\chi$--$g_D$ plane. For small scalar mixing and $m_V\ll m_\chi$, annihilation into longitudinal dark photons gives $\langle\sigma v\rangle\propto m_\chi^2/v_\Phi^4$ at fixed $m_{h_2}/m_\chi$ away from the scalar resonance. Maintaining the observed relic abundance therefore requires larger $v_\Phi$ for heavier dark matter. At fixed $m_V$, this implies $g_D\propto m_\chi^{-1/2}$ through $m_V=g_Dv_\Phi$, consistent with the overall trend in Fig.~\ref{fig:six_gd}. The spread in $g_D$ at a given $m_\chi$ reflects the variation of $m_V$ and $m_{h_2}/m_\chi$.

We characterize the low energy contribution relative to the candidate window by $R_{\rm low}=N_L/N_C$. For BP3, combining the EFT2024 efficiency with a simplified Gaussian energy resolution would yield $R_{\rm low}\simeq2.32$, exceeding the 2.3 threshold. With the NEST detector response, however, BP3 satisfies the selection criterion with $R_{\rm low}\simeq2.20$. The positive correlation between $N_C$ and $R_{\rm low}$ in the right panel of Fig.~\ref{fig:six_gd} reflects the competition between recoil kinematics and the SPI constraint. At fixed dark matter mass, increasing the mass splitting shifts the characteristic recoil energy upward and suppresses the low energy contribution. However, the decay rate into three photons increases steeply with $\delta$, resulting in a more stringent upper bound on the kinetic mixing and hence a smaller allowed recoil yield. The light green region corresponds to $N_C>0.1$ and $R_{\rm low}<2.3$, while the dark green region further requires $N_C>N_L$. For $1<R_{\rm low}<2.3$, candidate yields of $N_C\simeq0.3$--$0.5$ still correspond to an expected event count of order unity over the reconstructed energy range of $14$--$271~\mathrm{keV}$, since $N_{\rm win}=N_C(1+R_{\rm low})$. Although some parameter points with $R_{\rm low}<2.3$ reach $N_C\gtrsim1$, shifting the recoil spectrum toward higher energies to suppress $R_{\rm low}$ can also increase the event yield in the high energy sideband. While $R_{\rm low}$ characterizes the recoil spectral shape, the condition on $N_{\rm SB}$ constrains the expected event count in the separate $S1$--$S2$ sideband. Motivated by the 90\% Poisson upper limit for zero observed events, we impose $N_{\rm SB}\leq2.3$ as a screening criterion to determine the maximum candidate yield. Including the sideband constraint~\cite{Dent2026,Sheikh2026} gives
\begin{equation}
N_C^{\max}
=\min\left(N_C,\frac{2.3}{r_{\rm SB}}\right),
\label{eq:sideband_cap}
\end{equation}
where $r_{\rm SB}=N_{\rm SB}/N_C$ is evaluated at a common signal normalization. The high energy sideband response involves an extrapolation of the NEST response model and the assumed overall acceptance of $0.96$.

\begin{figure*}[t]
\centering
\includegraphics[width=0.9942\textwidth]{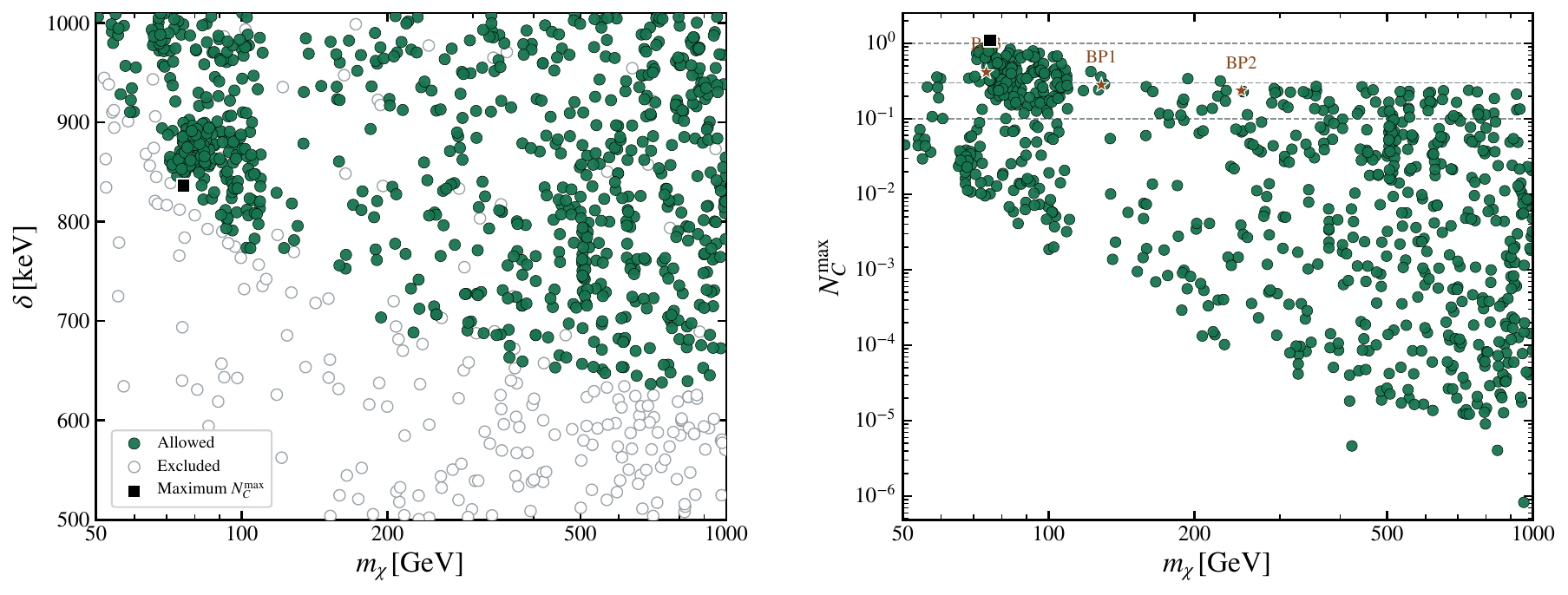}
\caption{The left panel shows the distributions of the scanned points in the $m_\chi$--$\delta$ plane. The right panel shows the corresponding maximum candidate yields $N_C^{\max}$ with the NEST $S1$--$S2$ sideband constraint imposed. Filled and open circles denote allowed and excluded points, respectively. Stars indicate the benchmark points in Table~\ref{tab:recoilbench}, while black squares mark the point with the largest $N_C^{\max}$.}
\label{fig:six_count}
\end{figure*}

The constraints on the recoil yield further restrict the mass spectrum of the dark scalars, as shown in Fig.~\ref{fig:six_count}. In the left panel, the samples satisfying the relic abundance requirement and the joint selection with $R_{\rm low}<2.3$ lie predominantly above $\delta\simeq700~\mathrm{keV}$, with a few solutions extending down to about $640~\mathrm{keV}$. Smaller mass splittings tend to shift the recoil spectrum toward lower energies, increasing the relative contribution to $N_L$. The lower boundary of the samples passing the adopted criteria decreases with increasing $m_\chi$, as expected from the kinematic relation $\delta=E_R^\star(1+m_A/m_\chi)$. Larger values of $N_C^{\max}$ are obtained mainly at smaller $m_\chi$, partly due to the larger local number density. The samples with $N_C^{\max}\geq0.5$ are concentrated in the ranges
\begin{align}
m_\chi &\simeq 71\text{--}106~\mathrm{GeV}, \nonumber\\
\delta &\simeq 773\text{--}868~\mathrm{keV}.
\label{eq:high_yield_mass_ranges}
\end{align}
The mass ranges in Eq.~\eqref{eq:high_yield_mass_ranges} imply a technically natural hierarchy of $\kappa/|\lambda_A|\simeq 3\delta/(2m_\chi)\sim10^{-5}$. Among the viable samples, the largest candidate yield occurs at $m_\chi\simeq76~\mathrm{GeV}$ and $\delta\simeq836~\mathrm{keV}$, with $m_V\simeq1.23~\mathrm{GeV}$, $g_D\simeq1.48\times10^{-3}$ and $\epsilon\simeq6.84\times10^{-5}$. Solving the coupled Boltzmann equations for all four dark scalars at this point gives $\Omega_\chi h^2\simeq0.118$ and $f_s\simeq0.498$. The corresponding recoil yields are $N_C^{\max}\simeq1.10$, $N_L\simeq2.51$ and $N_{\rm SB}\simeq2.21$.

\FloatBarrier
\section{Conclusions}\label{sec:conclusions}
The aligned vacuum of a single complex scalar triplet generates the dark photon mass and preserves two independent $Z_2$ parities. These parities stabilize $a_2$ and $a_3$ independently and forbid annihilation between different dark flavors into $VV$ and $h_2h_2$. The technically natural mass splitting $\delta\simeq\kappa v_\Phi^2/m_\chi$ sets the characteristic recoil energy of exothermic scattering.

The thermal relic abundance is mainly determined by $\chi\chi\to VV$ and $\chi\chi\to h_2h_2$ in the parameter region of interest, while annihilation into SM particles is suppressed. At fixed $m_V$, the relic abundance requirement favors smaller dark gauge couplings for heavier dark matter, consistent with $g_D\propto m_\chi^{-1/2}$. The samples passing the adopted criteria predominantly lie in the range $2\times10^{-4}\lesssim g_D\lesssim4\times10^{-3}$. The excited state fraction remains substantial because conversion processes become inefficient before significant Boltzmann suppression, providing the initial states for exothermic nuclear scattering.

We constrain the model using the observed relic abundance, the LZ elastic scattering limits, Higgs measurements, BaBar dark photon searches and INTEGRAL/SPI photon observations. We further impose the recoil requirements $R_{\rm low}<2.3$ and $N_{\rm SB}\leq2.3$. Among these constraints, the LZ elastic scattering limits favor a small Higgs portal coupling $\lambda_{H\Phi}$, typically of order $10^{-3}$ or smaller in the region yielding appreciable exothermic signals, without requiring a suppression of the vector portal interaction. The competition between the suppression of low energy recoils and the photon constraints restricts the mass splitting generated by the $A_4$ scalar potential. Although the viable dark matter masses extend to the TeV scale, appreciable recoil yields near the LZ candidate energy favor $m_\chi\sim100~\mathrm{GeV}$. Requiring $N_C^{\max}\geq0.5$ selects samples with $m_\chi\simeq71$--$106~\mathrm{GeV}$ and $\delta\simeq773$--$868~\mathrm{keV}$. Through the scalar mass relation $\delta/m_\chi\simeq2\kappa/(3|\lambda_A|)$, this mass spectrum implies a characteristic hierarchy $\kappa/|\lambda_A|\sim10^{-5}$ in the $A_4$ scalar potential. Such a small $\kappa$ is technically natural owing to the restoration of relative phase symmetries in the limit $\kappa\to0$.

Such mass splittings allow the exothermic recoil spectrum to peak at high energies. Under the adopted EFT2024 NEST detector response and sideband acceptance, the largest candidate yield among the viable samples is $N_C^{\max}\simeq1.10$, accompanied by $N_L\simeq2.51$ and $N_{\rm SB}\simeq2.21$. The nuclear recoil yield $N_C$ and the three-photon flux $\Phi_{3\gamma}$ from $s_j\to a_j+3\gamma$ share the factor $(g_D\epsilon)^2f_s$. For a fixed mass spectrum and a spatially uniform excited state fraction, their ratio is independent of the overall vector portal coupling and $f_s$. Searches for high energy nuclear recoils and diffuse sub-MeV photons can thus provide complementary constraints on the same dark sector transition.

\begin{acknowledgments}
We thank James B. Dent and Jayden L. Newstead for bringing the issue with the published LZ nuclear recoil efficiency to our attention, providing preliminary estimates for our benchmarks and sharing their NEST simulation code and response data. This work is supported by the National Natural Science Foundation of China (NSFC) under Grant Nos.~12675143 and 12275367, the Fundamental Research Funds for the Central Universities, and the Sun Yat-Sen University Science Foundation.
\end{acknowledgments}

\appendix
\section{Dark Matter Annihilation Cross Sections}\label{app:annihilation}
We present the annihilation cross sections for $i_ji_j\to VV,h_2h_2$, where $i=a,s$ and $j=2,3$. The relevant interactions from the scalar kinetic term are
\begin{align}
\mathcal L\supset{}&
g_DV_\mu\sum_{j=2,3}
(s_j\partial^\mu a_j-a_j\partial^\mu s_j)
\nonumber\\
&+g_D^2V_\mu V^\mu
\left[\frac12\sum_{j=2,3}(a_j^2+s_j^2)
+v_\Phi h_\Phi\right].
\end{align}

In the scalar mass basis, the vector couplings are $g_{h_1VV}=-2g_D^2v_\Phi \sin\alpha$ and $g_{h_2VV}=2g_D^2v_\Phi \cos\alpha$. The scalar couplings are $g_{i1}=g_h\cos\alpha-g_i\sin\alpha$ and $g_{i2}=g_h\sin\alpha+g_i\cos\alpha$, where $g_h=\lambda_{H\Phi}v$ and $g_{a,s}=(2\lambda-\lambda_A\mp2\kappa)v_\Phi$. For $i_j(p_1)i_j(p_2)\to V(k_1)V(k_2)$, the amplitude is $\mathcal M_{ii\to VV}=T_i^{\mu\nu}\epsilon_\mu^*(k_1)\epsilon_\nu^*(k_2)$, where the contact, $s$, $t$ and $u$ channel contributions give
\begin{align}
T_i^{\mu\nu}={}&
\left[
2g_D^2+\sum_{r=1,2}
\frac{g_{ir}g_{h_rVV}}{D_r(s)}
\right]g^{\mu\nu}
\nonumber\\
&+g_D^2
\frac{(2p_1-k_1)^\mu(2p_2-k_2)^\nu}
{t-m_{\bar i}^2}
\nonumber\\
&+g_D^2
\frac{(2p_2-k_1)^\mu(2p_1-k_2)^\nu}
{u-m_{\bar i}^2}.
\label{eq:ann-vv}
\end{align}

Here $D_r(s)=s-m_{h_r}^2+im_{h_r}\Gamma_{h_r}$, with $\bar i=s$ for $i=a$ and vice versa. The polarization summed squared amplitude is $\sum_{\rm pol}|\mathcal M_{ii\to VV}|^2=T_i^{\mu\nu}T_i^{*\rho\sigma}P_{\mu\rho}(k_1)P_{\nu\sigma}(k_2)$, where $P_{\mu\nu}(k)=-g_{\mu\nu}+k_\mu k_\nu/m_V^2$. For $m_V\ll m_\chi$, the longitudinal polarization satisfies $\epsilon_L^\mu(k)\simeq k^\mu/m_V$~\cite{ChanowitzGaillard1985}. In the limit of negligible scalar mixing and mass splitting, the leading contact, $t$ and $u$ channel contributions cancel, leaving $\mathcal M_{ii\to V_LV_L}\simeq(2\lambda-\lambda_A)s/(s-m_{h_2}^2)$ away from the scalar resonance. The relation $g_D/m_V=1/v_\Phi$ removes the explicit gauge coupling suppression. The nonrelativistic cross section becomes
\begin{equation}
(\sigma v_{\rm rel})_{ii\to V_LV_L}
\simeq
\frac{1}{64\pi m_\chi^2}
\left[
\frac{4(2\lambda-\lambda_A)m_\chi^2}
{4m_\chi^2-m_{h_2}^2}
\right]^2.
\label{eq:ann-longitudinal-sigmav}
\end{equation}

For $i_ji_j\to h_2h_2$, the quartic coupling is $g_{iih_2h_2}=\lambda_{H\Phi}\sin^2\alpha+(g_i/v_\Phi)\cos^2\alpha$. Defining $\lambda_\Phi\equiv\lambda+\lambda_A+\kappa$, the cubic couplings $g_{r22}=\partial^3 V/(\partial h_r\partial h_2^2)$ evaluated at the vacuum are
\begin{align}
g_{122}={}&6\lambda_Hv\cos\alpha \sin^2\alpha
-6\lambda_\Phi v_\Phi \sin\alpha \cos^2\alpha
\nonumber\\
&+\lambda_{H\Phi}\left[
v_\Phi(2\cos^2\alpha\sin\alpha-\sin^3\alpha)
+v(\cos^3\alpha-2\sin^2\alpha\cos\alpha)
\right],
\nonumber\\
g_{222}={}&6\lambda_Hv\sin^3\alpha
+6\lambda_\Phi v_\Phi \cos^3\alpha
\nonumber\\
&+3\lambda_{H\Phi}\sin\alpha \cos\alpha
(v_\Phi \sin\alpha+v\cos\alpha).
\end{align}

The corresponding amplitude, up to an overall sign, is
\begin{equation}
\begin{aligned}
\mathcal M_{ii\to h_2h_2}
&=g_{iih_2h_2}
+\sum_{r=1,2}\frac{g_{ir}g_{r22}}{D_r(s)}\\
&\quad+g_{i2}^2
\left[
\frac{1}{t-m_i^2}
+\frac{1}{u-m_i^2}
\right].
\end{aligned}
\label{eq:ann-h2h2}
\end{equation}

Including the symmetry factor for identical final particles, the annihilation cross sections are
\begin{equation}
\sigma_{ii\to XX}v_{\rm rel}
=\frac{\beta_X}{32\pi s}
\int_{-1}^{1}\dd\cos\theta\,
|\mathcal M_{ii\to XX}|^2,
\label{eq:ann-sigmav}
\end{equation}

where $X=V,h_2$, $\beta_X=\sqrt{1-4m_X^2/s}$ and $v_{\rm rel}=2\sqrt{1-4m_i^2/s}$. The squared amplitude includes the polarization sum for $X=V$. The thermal average is given by~\cite{Gondolo1991}
\begin{align}
\langle\sigma v\rangle_{ii\to XX}
={}&
\frac{1}{8m_i^4TK_2^2(m_i/T)}
\nonumber\\
&\times\int_{s_{\min}}^\infty \dd s\,
\sigma_{ii\to XX}(s)(s-4m_i^2)
\nonumber\\
&\times\sqrt{s}K_1(\sqrt{s}/T),
\label{eq:ann-thermal}
\end{align}

where $s_{\min}=\max(4m_i^2,4m_X^2)$ and $K_n$ are modified Bessel functions of the second kind. For $m_{h_2}>m_i$, the $h_2h_2$ channel is thermally suppressed by the leading Boltzmann factor $e^{-2(m_{h_2}-m_i)/T}$~\cite{Griest1991,DAgnoloRuderman2015}.

\section{Radiative Decay and Photon Flux}\label{app:decay}
For the transition $s_j(p)\to a_j(p')+3\gamma$, the scalar current is $\langle a_j(p')|J_D^\mu|s_j(p)\rangle=(p+p')^\mu$, with $q=p-p'$. The decay amplitude mediated by a virtual dark photon is
\begin{equation}
\mathcal M_{3\gamma}^{(j)}=\frac{g_D\epsilon e}{m_V^2-q^2}(p+p')_\mu T^\mu,
\label{eq:3gamplitude}
\end{equation}

where $T^\mu$ denotes the electromagnetic current matrix element into three photons through the electron loop. Electromagnetic gauge invariance implies $q_\mu T^\mu=0$ and $k_{i\nu_i}T^{\mu\nu_1\nu_2\nu_3}=0$. The decay width is $\Gamma_{3\gamma}^{(j)}=(2m_{s_j}3!)^{-1}\int\dd\Phi_4\sum_{\rm pol}|\mathcal M_{3\gamma}^{(j)}|^2$, where $\dd\Phi_4$ denotes the Lorentz invariant four body phase space and $3!$ accounts for identical photons. Defining $Q=\sqrt{q^2}$ and $P_{\mu\nu}=-g_{\mu\nu}+q_\mu q_\nu/q^2$, the integrated tensor is $H_{\mu\nu}=2Q\Gamma_{V^*\to3\gamma}(Q)P_{\mu\nu}$, including the electromagnetic coupling, kinetic mixing and identical particle factor. The scalar current satisfies $(p+p')^\mu(p+p')^\nu P_{\mu\nu}=\lambda(m_{s_j}^2,m_{a_j}^2,q^2)/q^2$, where $\lambda(x,y,z)=(x-y-z)^2-4yz$ is the Källén function. Factorizing the phase space as $\dd\Phi_4=(\dd q^2/2\pi)\dd\Phi_2\dd\Phi_3$, we obtain
\begin{equation}
\begin{aligned}
\Gamma_{3\gamma}^{(j)}
&=\frac{g_D^2}{16\pi^2m_{s_j}^3}\int_0^{\delta_j^2}\dd q^2\\
&\quad\times\frac{\lambda^{3/2}(m_{s_j}^2,m_{a_j}^2,q^2)}
{\sqrt{q^2}(m_V^2-q^2)^2}\Gamma_{V^*\to3\gamma}(\sqrt{q^2}).
\end{aligned}
\label{eq:scalarspectral}
\end{equation}

For $\delta_j\ll m_\chi,m_V$, the Källén function reduces to $\lambda^{3/2}\simeq8m_\chi^3(\delta_j^2-q^2)^{3/2}$, giving
\begin{equation}
\begin{aligned}
\Gamma_{3\gamma}^{(j)}
&\simeq\frac{g_D^2}{2\pi^2m_V^4}\int_0^{\delta_j^2}\frac{\dd q^2}{\sqrt{q^2}}\\
&\quad\times(\delta_j^2-q^2)^{3/2}\Gamma_{V^*\to3\gamma}(\sqrt{q^2}).
\end{aligned}
\label{eq:scalarlimit}
\end{equation}

In the Euler--Heisenberg limit $Q\ll m_e$, the virtual dark photon width is~\cite{Krnjaic2025,McDermott2018}
\begin{equation*}
\Gamma_{V^*\to3\gamma}^{\rm EH}(Q)=17\alpha_{\rm em}^4\epsilon^2Q^9/(2^7 3^6 5^3\pi^3m_e^8).
\end{equation*}
Substituting this expression into Eq.~\eqref{eq:scalarlimit} gives
\begin{equation}
\begin{aligned}
\Gamma_{3\gamma}^{(j),{\rm EH}}
&\simeq\frac{2^9}{3\cdot5\cdot7\cdot11\cdot13}\frac{g_D^2}{4\pi^2}\\
&\quad\times\left(\frac{\delta_j}{m_V}\right)^4\Gamma_{V^*\to3\gamma}^{\rm EH}(\delta_j).
\end{aligned}
\label{eq:HEscalar}
\end{equation}

Near the electron-pair threshold, we approximate the decay width as $\Gamma_{3\gamma}^{(j)}\simeq R_{\rm loop}(\delta_j)\Gamma_{3\gamma}^{(j),{\rm EH}}$ using the fermionic loop correction from Ref.~\cite{Krnjaic2025}. For a spin-averaged fermionic transition with the same masses and vector coupling, the ratio of the fermionic and scalar differential widths is
\begin{equation*}
\frac{\mathrm{d}\Gamma_F/\mathrm{d}q^2}{\mathrm{d}\Gamma_S/\mathrm{d}q^2}=1+\frac{3q^2}{(m_s+m_a)^2-q^2}.
\end{equation*}
The two transitions therefore share the same leading current up to corrections of order $\delta_j^2/m_\chi^2$. The resulting SPI constraint remains approximate due to possible differences between the scalar and fermionic photon spectra.

To relate the radiative decay signal to the nuclear recoil yield, we write the recoil kernel entering Eq.~\eqref{eq:eliminate2} as
\begin{equation}
\begin{aligned}
\mathcal I_B
&=\frac{\mathcal E\rho_\chi e^2}{2\pi m_\chi}\sum_Aw_AZ_A^2\\
&\quad\times\int\dd E_R\,
\frac{F_A^2(Q)\bar\eta(v_{\min,A})}{(m_V^2+Q^2)^2}
K_B(E_R),
\end{aligned}
\label{eq:response-kernels}
\end{equation}

where $Q^2=2m_AE_R$, $\mathcal I=\mathcal I_C$, and $\bar\eta$ is averaged over the exposure. For the common mass spectrum of the two dark flavors, the decay kernel is $\mathcal G=R_{\rm loop}(\delta)\Gamma_{3\gamma}^{\rm EH}/(g_D\epsilon)^2$. For a spatially varying excited state fraction, Eq.~\eqref{eq:eliminate2} acquires a correction factor $\langle f_s\rangle_{\rm los}/f_s^{\rm local}$, where $\langle f_s\rangle_{\rm los}$ is weighted by the dark matter density over the line of sight and sky region $\Delta\Omega$.

\clearpage
\hypersetup{hidelinks}
\bibliographystyle{apsrev4-1}
\bibliography{references}

\end{document}